\documentclass[aps,prd,10pt,twocolumn,superscriptaddress,nofootinbib,floatfix]{revtex4-2}
\usepackage{amsmath,amssymb}
\usepackage{tikz}
\usepackage[colorlinks=true,linkcolor=blue,citecolor=blue,urlcolor=blue]{hyperref}
\usetikzlibrary{calc,decorations.markings,patterns}

\tikzset{
  prop/.style  = {line width=0.65pt},
  dprop/.style = {line width=0.65pt,double=black!22,double distance=0.8pt},
  overprop/.style = {dprop,preaction={double=none,draw=white,line width=3.5pt}},
  xprop/.style = {dprop,
     postaction={decorate,decoration={markings,
       mark=at position 0.5 with {\draw[double=none,line width=0.8pt,line cap=round,
                                   preaction={draw=white,line width=1.7pt}]
                                   (-2.6pt,-2.6pt)--(2.6pt,2.6pt)
                                   (-2.6pt,2.6pt)--(2.6pt,-2.6pt);}}}},
  blob/.style  = {circle,draw=black,fill=black!22,line width=0.5pt,
                  inner sep=0pt,minimum size=8pt},
  dblob/.style = {circle,draw=black,pattern=north east lines,line width=0.5pt,
                  inner sep=0pt,minimum size=8pt},
  bare/.style  = {circle,fill=black,inner sep=0pt,outer sep=0pt,minimum size=4.5pt},
}

\newcommand{\diag}[2][0.8]{\vcenter{\hbox{\begin{tikzpicture}[scale=#1]#2\end{tikzpicture}}}}

\newcommand{\Gder}{\diag{\draw[xprop] (-0.8,0)--(0.8,0);}}

\newcommand{\DbubbleAG}{\diag{
  \node[bare] (a) at (-0.6,0) {}; \node[blob] (b) at (0.6,0) {};
  \draw[dprop] (a) to[bend left=60] (b); \draw[dprop] (a) to[bend right=60] (b);
  \draw[prop] (a)--(-1.25,0); \draw[prop] (b)--(1.25,0);}}
\newcommand{\Dsnail}{\diag{
  \draw[prop] (-0.9,0)--(0.9,0);
  \draw[dprop] (0,0) .. controls (-1.0,1.2) and (1.0,1.2) .. (0,0);
  \node[bare] (a) at (0,0) {};}}
\newcommand{\Dsunset}{\diag{
  \node[bare] (a) at (-0.65,0) {}; \node[blob] (b) at (0.65,0) {};
  \draw[dprop] (a) to[bend left=65] (b); \draw[dprop] (a)--(b);
  \draw[dprop] (a) to[bend right=65] (b);
  \draw[prop] (a)--(-1.3,0); \draw[prop] (b)--(1.3,0);}}

\newcommand{\Dbarethree}{\diag{\node[bare] (a) at (0,0) {};
  \draw[prop] (a)--(90:0.75) (a)--(210:0.75) (a)--(330:0.75);}}
\newcommand{\Dfullthree}{\diag{\node[blob] (a) at (0,0) {};
  \draw[prop] (a)--(90:0.8) (a)--(210:0.8) (a)--(330:0.8);}}
\newcommand{\Dbarefour}{\diag{\node[bare] (a) at (0,0) {};
  \draw[prop] (a)--(45:0.75) (a)--(135:0.75) (a)--(225:0.75) (a)--(315:0.75);}}
\newcommand{\Dfullfour}{\diag{\node[blob] (a) at (0,0) {};
  \draw[prop] (a)--(45:0.8) (a)--(135:0.8) (a)--(225:0.8) (a)--(315:0.8);}}

\newcommand{\Dtriangle}{\diag{
  \node[blob] (a) at (90:0.62) {}; \node[blob] (b) at (210:0.62) {};
  \node[blob] (c) at (330:0.62) {};
  \draw[dprop] (a)--(b); \draw[dprop] (b)--(c); \draw[dprop] (c)--(a);
  \draw[prop] (a)--(90:1.3); \draw[prop] (b)--(210:1.3); \draw[prop] (c)--(330:1.3);}}
\newcommand{\DKtwothree}{\diag{
  \node[blob] (a) at (0,1.0) {}; \node[blob] (b) at (-0.95,-0.7) {};
  \node[blob] (c) at (0.95,-0.7) {};
  \node[blob] (u) at (-0.48,0.2) {}; \node[blob] (v) at (0.48,0.2) {};
  \draw[dprop] (a)--(u); \draw[dprop] (a)--(v); \draw[dprop] (b)--(u);
  \draw[dprop] (c)--(v); \draw[dprop] (b)--(v); \draw[overprop] (c)--(u);
  \draw[prop] (a)--(0,1.65); \draw[prop] (b)--(-1.5,-1.05); \draw[prop] (c)--(1.5,-1.05);}}

\newcommand{\Dfish}{\diag{
  \node[blob] (a) at (-0.6,0) {}; \node[blob] (b) at (0.6,0) {};
  \draw[dprop] (a) to[bend left=60] (b); \draw[dprop] (a) to[bend right=60] (b);
  \draw[prop] (a)--(-1.2,0.6) (a)--(-1.2,-0.6) (b)--(1.2,0.6) (b)--(1.2,-0.6);}}
\newcommand{\Dchain}{\diag{
  \node[blob] (a) at (-1.1,0) {}; \node[blob] (b) at (0,0) {}; \node[blob] (c) at (1.1,0) {};
  \draw[dprop] (a) to[bend left=60] (b); \draw[dprop] (a) to[bend right=60] (b);
  \draw[dprop] (b) to[bend left=60] (c); \draw[dprop] (b) to[bend right=60] (c);
  \draw[prop] (a)--(-1.7,0.6) (a)--(-1.7,-0.6) (c)--(1.7,0.6) (c)--(1.7,-0.6);}}
\newcommand{\Denvelope}{\diag{
  \node[blob] (a) at (-0.6,0.6) {}; \node[blob] (b) at (0.6,0.6) {};
  \node[blob] (c) at (0.6,-0.6) {}; \node[blob] (d) at (-0.6,-0.6) {};
  \draw[dprop] (a)--(b); \draw[dprop] (b)--(c); \draw[dprop] (c)--(d); \draw[dprop] (d)--(a);
  \draw[dprop] (a)--(c); \draw[overprop] (b)--(d);
  \draw[prop] (a)--(-1.1,1.1) (b)--(1.1,1.1) (c)--(1.1,-1.1) (d)--(-1.1,-1.1);}}

\newcommand{\Dsixpoint}{\diag{
  \node[blob] (a) at (90:0.72) {}; \node[blob] (b) at (210:0.72) {};
  \node[blob] (c) at (330:0.72) {};
  \draw[dprop] (a)--(b); \draw[dprop] (b)--(c); \draw[dprop] (c)--(a);
  \draw[prop] (a)--($(a)+(60:0.75)$) (a)--($(a)+(120:0.75)$)
              (b)--($(b)+(180:0.75)$) (b)--($(b)+(240:0.75)$)
              (c)--($(c)+(300:0.75)$) (c)--($(c)+(0:0.75)$);}}
\newcommand{\Dbox}{\diag{
  \node[blob] (a) at (-0.6,0.6) {}; \node[blob] (b) at (0.6,0.6) {};
  \node[blob] (c) at (0.6,-0.6) {}; \node[blob] (d) at (-0.6,-0.6) {};
  \draw[dprop] (a)--(b); \draw[dprop] (b)--(c); \draw[dprop] (c)--(d); \draw[dprop] (d)--(a);
  \draw[prop] (a)--(-1.1,1.1) (b)--(1.1,1.1) (c)--(1.1,-1.1) (d)--(-1.1,-1.1);}}

\newcommand{\DbubbleAGderline}{\diag{
  \node[bare] (a) at (-0.6,0) {}; \node[blob] (b) at (0.6,0) {};
  \draw[xprop] (a) to[bend left=60] (b); \draw[dprop] (a) to[bend right=60] (b);
  \draw[prop] (a)--(-1.25,0); \draw[prop] (b)--(1.25,0);}}
\newcommand{\DbubbleAGdervert}{\diag{
  \node[bare] (a) at (-0.6,0) {}; \node[dblob] (b) at (0.6,0) {};
  \draw[dprop] (a) to[bend left=60] (b); \draw[dprop] (a) to[bend right=60] (b);
  \draw[prop] (a)--(-1.25,0); \draw[prop] (b)--(1.25,0);}}

\newcommand{\DGderexpanded}{\diag{
  \node[circle,draw=black,pattern=north east lines,inner sep=0pt,minimum size=9pt] (x) at (0,0) {};
  \draw[dprop] (-1.0,0)--(x); \draw[dprop] (x)--(1.0,0);}}

\newif\ifdraft
\drafttrue

\newcommand{\dd}{\mathrm{d}}
\newcommand{\Sk}{\mathcal{S}}

\begin{document}

\title{A point of divergence: quantum field theory without infinities}

\author{Yulia Ageeva}
\affiliation{Institute for Nuclear Research of the Russian Academy of Sciences,
60th October Anniversary Prospect, 7a, 117312 Moscow, Russia}
\affiliation{Institute for Theoretical and Mathematical Physics,
M.V. Lomonosov Moscow State University, 119991 Moscow, Russia}
\affiliation{Department of Particle Physics and Cosmology, Physics Faculty,
M.V. Lomonosov Moscow State University, 119991 Moscow, Russia}
\author{Mikhail Shaposhnikov}
\affiliation{Institute of Physics, \'Ecole Polytechnique F\'ed\'erale de Lausanne (EPFL),
CH-1015 Lausanne, Switzerland}
\author{Inar Timiryasov}
\affiliation{Niels Bohr Institute, University of Copenhagen, Jagtvej 155A,
2200 Copenhagen N, Denmark}

\begin{abstract}
As soon as one goes beyond the tree approximation, quantum field theory produces integrals that
are infinite. The standard way to deal with them, renormalisation, absorbs the infinities into the
parameters of the Lagrangian, which are not observable and become infinite themselves. We show that
a different formulation is possible in which no infinity appears at all. A quantum field theory can
be written as a closed system of equations for two objects, the full propagator and the full
interaction vertex, which contain only the mass and the coupling defined through these Green's
functions. All other Green's functions are expressed through these two. No infinity appears at any
step of the perturbative solution of these equations, and the parameters of the Lagrangian never have to be computed.
\end{abstract}

\maketitle

\section{Introduction}

In the tree approximation, quantum field theory contains no ultraviolet divergences. The tree diagrams are products of
propagators and coupling constants, and the parameters of the Lagrangian (the mass and the
coupling) are, at this level, the measured mass of the particle and the measured strength of its
interaction. The trouble begins with the first loop. The quantum corrections to the propagator
and to the vertices contain integrals over the momenta of virtual particles, and these integrals
are infinite.

This was discovered already in the early 1930s \cite{Oppenheimer:1930zz,Weisskopf:1939zz}, and for
more than a decade it was considered by many as a sign that quantum field theory is
inconsistent. The situation changed after the measurement of the Lamb shift
\cite{Lamb:1947zz}. Bethe, Tomonaga, Schwinger, Feynman and Dyson
\cite{Bethe:1947id,Tomonaga:1946zz,Schwinger:1948iu,Feynman:1949zx,Dyson:1949bp} understood that if the
mass and the charge in the Lagrangian are not identified with the observed ones, but are
considered as unobservable ``bare'' parameters, then all infinities can be absorbed into them,
and the relations between observable quantities come out finite. This procedure, called
renormalisation, was later made mathematically rigorous by Bogoliubov, Parasiuk, Hepp and
Zimmermann \cite{Bogoliubov:1957gp,Bogolyubov:1959bfo,Hepp:1966eg,Zimmermann:1969jj}, received a
physical interpretation from Wilson \cite{Wilson:1973jj}, and became the language of the Standard
Model. Its success is beyond doubt. Still, the founders were not happy with it (Feynman called it
``a dippy process'' \cite{Feynman:1985qed}), and the price is visible even today: in this language
the parameters of the Lagrangian are infinite (or, with a cutoff $\Lambda$, depend strongly on it),
and every physical quantity is obtained as a difference of large numbers. A well known
consequence is the ``naturalness'' problem: the Higgs boson mass seems to require a fine-tuning
of the bare mass against corrections of order $\Lambda^2$ \cite{Susskind:1978ms,tHooft:1979rat}.
As was argued in Ref.~\cite{Mooij:2021ojy}, this apparent fine-tuning
arises from the formalism of multiplicative renormalisation. For a review of the
naturalness problem and the different views on it, see Ref.~\cite{Dvali:2026rmp} and references therein.

With hindsight, one may say that at that moment the development of quantum field theory passed
through a ``point of divergence'', and that another road was open. The observation is simple. The
parameters of the Lagrangian are never measured. What is measured are the Green's functions:
the propagator, which tells us the mass of the particle, and the vertices, which tell us how
strongly particles interact. So one may try to write the theory directly as a set of equations
for the measurable Green's functions, in which the Lagrangian parameters do not appear at all.
We will show that this can be done, and that in such a formulation no infinity appears: neither a
regulator nor infinite parameters are needed, and every step can be followed with no more than the
knowledge of tree diagrams. Since the solution coincides with that of renormalised perturbation theory,
it is finite to all orders. Moreover, no infinite integral has to be computed at any intermediate step: this follows,
at every order, from the structure of the equations \cite{Ageeva:2026long}, and we have verified it explicitly through two loops.

The construction rests on three ideas. First, all Green's functions with sufficiently many legs
are expressed, through the skeleton expansion of Dyson \cite{Dyson:1949ha}, in terms of only two
objects, the full propagator and the full interaction vertex. Second, these two objects obey a
closed system of equations, a generalisation of the Schwinger--Dyson equations
\cite{Schwinger:1951ex,Schwinger:1951hq,Dyson:1949ha}, in which the vertex is expressed through a
special class of ``primitive'' diagrams. Third, the infinities of these equations have exactly the
same form as the terms containing the Lagrangian parameters, and disappear together with them when
the equations are differentiated a few times with respect to the mass or the momenta (or when
finite differences are taken).

All three ideas have a history, and we do not claim them as ours. The closed systems of
equations for the propagator and the vertex in scalar theories were derived in the 1970s by
Vasil'ev, Kazanskii and Pis'mak
\cite{Kazanskii:1972sa,Vasilev:1973tu,Pismak:1974yp,Vasilev:1974ze,Vasilev:1974ac,Vasiliev:1998cq},
generalising the earlier work on the full propagator
\cite{Luttinger:1960ua,Baym:1962sx,deDominicis:1964zz,J.Math.Phys.5.31,Cornwall:1974vz}. Differentiation
with respect to momenta was used by Ward and Salam \cite{Ward:1950xp,Ward:1951dmh,Ward:1951pps,Salam:1951sm} and by Baker and
Lee \cite{Baker:1976vz}, and 't~Hooft proposed to use differences of Green's functions at
different momenta \cite{tHooft:2004bkn}. Bellon and Russo applied the differentiation to the
Schwinger--Dyson equations of the $\phi^3$ theory in six dimensions, written in terms of
renormalised quantities \cite{Bellon:2020qlx}. A formulation without infinities based on the
Callan--Symanzik equations \cite{Callan:1970yg,Symanzik:1970rt} was developed in
\cite{Blaer:1974foy,Mooij:2021ojy,Mooij:2021lbc,Mooij:2024rys,Ageeva:2024qie,Ageeva:2025dbe}, but it
is not convenient for computations, since it requires Green's functions with extra insertions. What
we add is the following: we put these ingredients together into a closed and finite system of
equations for the measurable quantities, which is suitable for practical computations; we have
checked that its solution reproduces the known results up to two loops, including the most
delicate diagrams \cite{Ageeva:2026long}.

The paper is organised as follows. In Section~\ref{sec:skeleton} we introduce the skeleton
expansion, the primitive diagrams and the closed system of equations. In Section~\ref{sec:finite}
we explain how these equations are made finite, and Section~\ref{sec:concl} contains the conclusions. A detailed account, with explicit
computations, is given in the companion paper \cite{Ageeva:2026long}.

\section{Skeleton expansion and primitive diagrams}
\label{sec:skeleton}

\textit{Two theories.} We consider a real scalar field in Euclidean space (imaginary time, where
all integrals are simpler) with one of the two actions
\begin{subequations}
\label{eq:action}
\begin{align}
S_{\phi^4}&=\int\dd^4x\left[\frac12(\partial\phi)^2+\frac12\mu^2\phi^2+\frac{h}{4!}\phi^4\right],\\
S_{\phi^3}&=\int\dd^6x\left[\frac12(\partial\phi)^2+\frac12\mu^2\phi^2+\frac{h}{3!}\phi^3\right],
\end{align}
\end{subequations}
in four and six dimensions, respectively. In both cases the coupling $h$ is dimensionless,
and these are the simplest theories with this property. We will call $\mu^2$ and $h$ the
parameters of the action.\footnote{In the $\phi^3$ theory we assume that $\langle\phi\rangle=0$, so that diagrams
with one external leg do not appear.}

\begin{figure}[t]
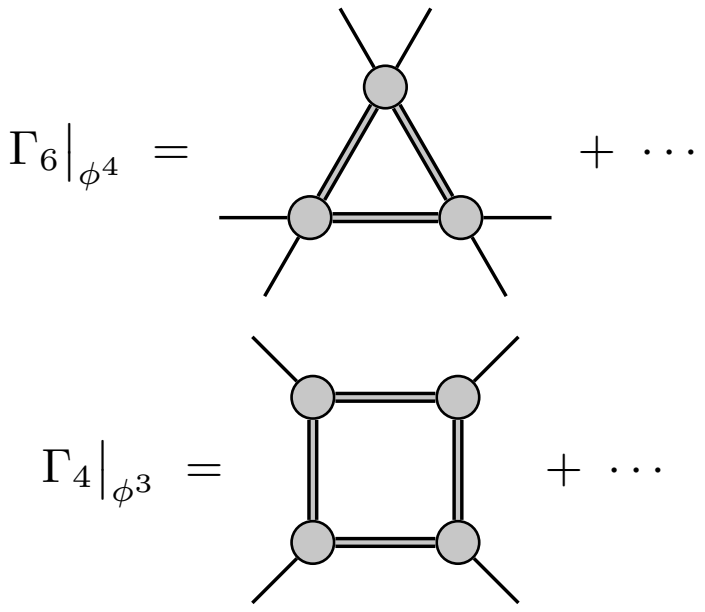

\centering
$\displaystyle \Gamma_6\big|_{\phi^4} \;=\; \Dsixpoint \;+\;\cdots$\\[6pt]
$\displaystyle \Gamma_4\big|_{\phi^3} \;=\; \Dbox \;+\;\cdots$
\caption{The lowest skeleton diagrams for the six-point vertex in $\phi^4$ theory (top) and for
the four-point vertex in $\phi^3$ theory (bottom). Grey-filled double lines denote full
propagators $G$ and grey circles denote full fundamental vertices $\Gamma$.
Single lines denote external legs. Crossings without a dot or circle do not represent vertices. Permutations of external legs are implied.}
\label{fig:skeletons}
\end{figure}

\textit{Green's functions.} The objects we are interested in are the full propagator $G(p)$, the
Fourier transform of $\langle\phi(x)\phi(0)\rangle$, and the vertices $\Gamma_n(p_1,\dots,p_n)$: the
sums of all diagrams with $n$ external legs (with the external propagators removed) which cannot
be split into two parts by cutting one line (all momenta are incoming, $\sum_ip_i=0$). At tree
level $G=1/(p^2+\mu^2)$, and the fundamental vertex, $\Gamma_4$ in the $\phi^4$ theory and $\Gamma_3$
in the $\phi^3$ theory, which we denote simply by $\Gamma$, is equal to $h$. Beyond the tree level
we write
\begin{equation}
G^{-1}(p)=p^2+\mu^2-\Sigma(p)\,,
\label{eq:Sigma}
\end{equation}
where $\Sigma(p)$, the ``mass operator'', is the sum of all loop diagrams with two legs which cannot
be split by cutting one line.

\textit{Mass and coupling.} The parameters of the action are not measured directly; what can be
measured is expressed through the Green's functions. We label the theory by the mass $m$ and the
coupling $\lambda$ ($g$ for $\phi^3$) defined through $G$ and $\Gamma$ at zero momenta,
\begin{equation}
G^{-1}(p)=m^2+p^2+O(p^4)\ \text{as}\ p\to0,\; \Gamma(0,...,0)=\lambda\,,
\label{eq:phys}
\end{equation}
with $\lambda$ replaced by $g$ for $\phi^3$. To simplify the notation, below we write $\lambda$ in both cases.
The coefficient in front of $p^2$ fixes the normalisation of the field, which is a matter of
convention; to have it equal to one, one rescales the field, so that the action parameters get some
constant factors, which we do not write. These $m$ and $\lambda$ are not yet the quantities measured in
an experiment: the physical mass is the position of the pole of the propagator (after the continuation
to Minkowski space), and a measured coupling refers to a scattering process with particles on the mass
shell. However, once $G$ and $\Gamma$ are known, these observables are finite and calculable functions
of $m$ and $\lambda$. Equation~\eqref{eq:phys} is simply a convenient way to label the solutions; any other
definition through the Green's functions would serve equally well (in a massless theory, for example,
zero momentum is a singular point, and the definitions have to be made at nonzero momenta
\cite{Ageeva:2026long}). At tree level $m^2=\mu^2$ and $\lambda=h$; beyond it, the two sets of parameters
are different. Our goal is to compute $G$ and $\Gamma$ in terms of $m$ and $\lambda$ only.

\textit{Skeleton expansion.} Consider a vertex with $n>4$ legs in the $\phi^4$ theory, or $n>3$ legs
in the $\phi^3$ theory. Most of its diagrams are obtained from simpler ones by inserting loop
corrections into the lines (which turns a line into a full propagator) and into the fundamental
vertices (which turns a vertex into a full one). One can therefore replace all lines by full
propagators and all fundamental vertices by full ones, and keep only the diagrams which contain no
two-point and no fundamental-vertex subdiagrams. These are the skeleton diagrams of Dyson
\cite{Dyson:1949ha}, and the sum of skeletons gives $\Gamma_n$ exactly (Fig.~\ref{fig:skeletons}).
Thus all Green's functions are known once $G$ and $\Gamma$ are known.
For finite $G$ and $\Gamma$, the skeleton expansion gives ultraviolet-finite
vertices $\Gamma_n$ order by order for $n>4$ in $\phi^4$ theory and $n>3$ in
$\phi^3$ theory. In both cases the overall degree of divergence is negative,
and $G$ and $\Gamma$ already include all potentially divergent subdiagrams.

\begin{figure*}[t]
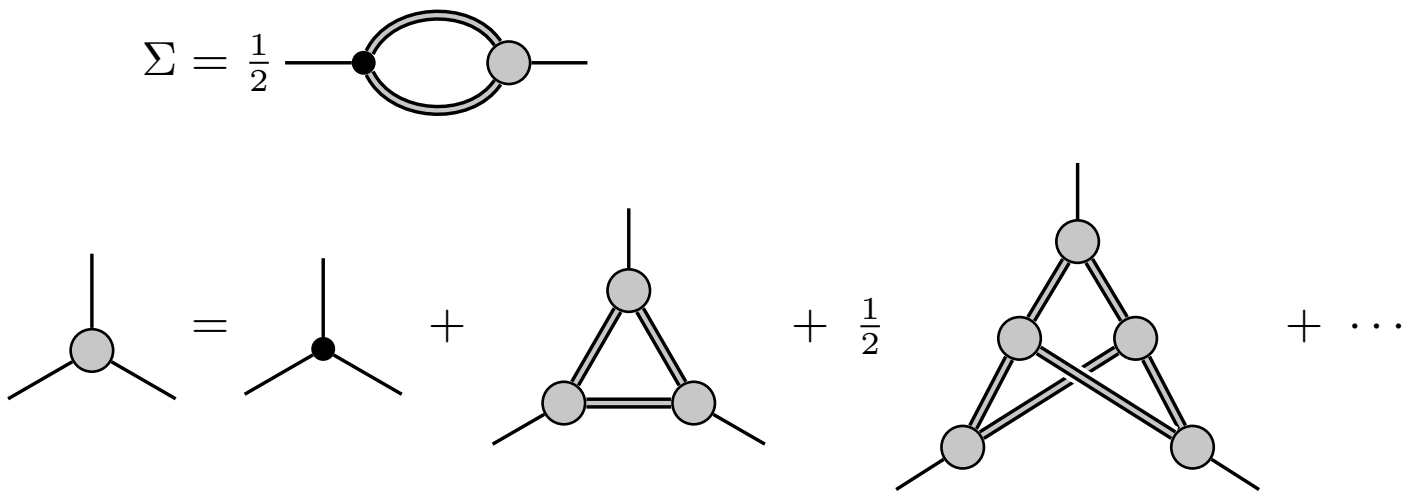

\centering
\begin{align*}
\Sigma &= \tfrac12\,\DbubbleAG\\[2pt]
\Dfullthree &= \Dbarethree \;+\; \Dtriangle \;+\;\tfrac12\,\DKtwothree\;+\;\cdots
\end{align*}
\caption{The closed system for the $\phi^3$ theory, Eqs.~\eqref{eq:SD3} and \eqref{eq:V3}. The black dot is
the coupling $h$ of the action; the other notations are as in Fig.~\ref{fig:skeletons}.}
\label{fig:phi3}
\end{figure*}

\begin{figure*}[t]
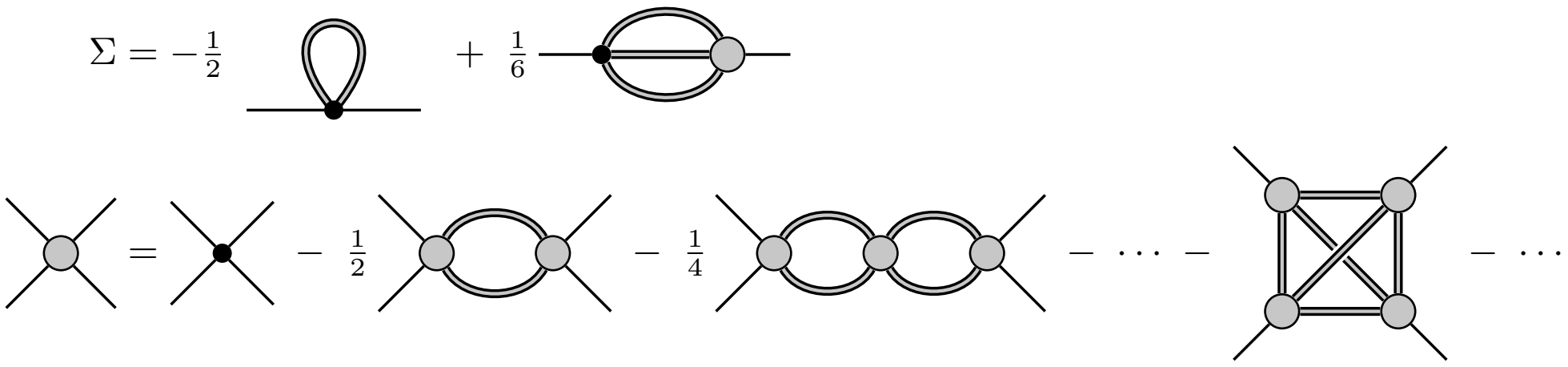

\centering
\begin{align*}
\Sigma &= -\tfrac12\,\Dsnail \;+\;\tfrac16\,\Dsunset\\[2pt]
\Dfullfour &= \Dbarefour \;-\;\tfrac12\,\Dfish\;-\;\tfrac14\,\Dchain\;-\;\cdots\;-\;\Denvelope\;-\;\cdots
\end{align*}
\caption{The closed system for the $\phi^4$ theory, Eqs.~\eqref{eq:SD4} and \eqref{eq:V4}. The fish and the
chains are summed over the three ways of pairing the external legs.}
\label{fig:phi4}
\end{figure*}

\textit{Closure and primitive diagrams.} It is a natural hypothesis that similar expressions for
$G$ and $\Gamma$ themselves lead to a closed system of equations for them. This is indeed the case,
as was shown by Vasil'ev, Kazanskii and Pis'mak
\cite{Kazanskii:1972sa,Vasilev:1973tu,Pismak:1974yp,Vasilev:1974ze,Vasilev:1974ac,Vasiliev:1998cq}
with the help of a generalisation of the effective action (a sketch of the derivation is given in
\cite{Ageeva:2026long}). The vertex is expressed through what is called primitive diagrams: the
diagrams whose lines are full propagators and whose vertices are full vertices, and which contain
no two-point and no fundamental-vertex subdiagrams. The same diagrams with free propagators and
vertices, the Feynman graphs without divergent subgraphs, have been studied extensively. In the
Hopf-algebraic description of perturbation theory they are the ``primitive elements''
\cite{Kreimer:1997dp,Connes:1999yr}, and the Green's functions obey ``combinatorial''
Dyson--Schwinger equations, in which they are obtained by inserting themselves into primitive graphs
\cite{Broadhurst:2000dq,Kreimer:2005rw,Kreimer:2006ua,Kreimer:2006gm}; this is the same structure as in
the equations below. The contribution of a primitive graph to the $\beta$-function is a single number,
its ``period'', and the periods of primitive graphs of the $\phi^4$ theory have been computed and
classified up to high orders \cite{Broadhurst:1995km,Schnetz:2008mp,Brown:2012ia,Balduf:2023ilc}. For
the $\phi^3$ theory one has
\begin{subequations}
\label{eq:phi3eqs}
\begin{align}
&\Sigma(p) = \frac{h}{2}\int_k G(k)\,G(p-k)\,\Gamma(-p,k,p-k)\,, \label{eq:SD3}\\
&\Gamma(p_1,p_2,p_3) = h + \int_k G(k)\,G(k+p_1)\,G(k-p_3)\,\Gamma_1\Gamma_2\Gamma_3 \nonumber\\
 &+ \text{(primitive diagrams with more loops)}\,, \label{eq:V3}
\end{align}
\end{subequations}
where $\int_k\equiv\int\dd^dk/(2\pi)^d$ and $\Gamma_1=\Gamma(p_1,k,-k-p_1)$, $\Gamma_2=\Gamma(p_2,k+p_1,p_3-k)$,
$\Gamma_3=\Gamma(p_3,k-p_3,-k)$ are the vertices at the corners of the triangle. The diagrammatic form of these equations is
shown in Fig.~\ref{fig:phi3}. For the $\phi^4$ theory the system reads (Fig.~\ref{fig:phi4})
\begin{subequations}
\label{eq:phi4eqs}
\begin{align}
\Sigma(p) &= -\frac{h}{2}\int_k G(k)
 +\frac{h}{6}\int_{k,q} G(k)\,G(q)\label{eq:SD4}\\
 &\quad\times G(p-k-q)\,\Gamma(-p,k,q,p-k-q)\,, \nonumber\\
\Gamma(p_1,\dots,p_4) &= h + \Sk[G,\Gamma](p_1,\dots,p_4)\,,\label{eq:V4}
\end{align}
\end{subequations}
where $\Sk$ is the sum of the loop diagrams in the second line of Fig.~\ref{fig:phi4}, starting with
the one-loop fish with coefficient $-1/2$. Here, besides the primitive diagrams,
there are chains of bubbles with fixed coefficients; they are needed because a chain of two bubbles
would otherwise be counted twice (the second bubble can be produced by dressing either vertex of
the first one). Such chains appear only in theories with quartic interactions.

The equations for $\Sigma$, \eqref{eq:SD3} and \eqref{eq:SD4}, are the Schwinger--Dyson equations, the exact
quantum version of the equation of motion. They are derived most simply from the path integral, using
the fact that the integral of a total derivative vanishes,
\begin{gather}
\int\mathcal D\phi\,\frac{\delta}{\delta\phi(x)}\left(\phi(y)\,e^{-S}\right)=0\nonumber\\
\Longrightarrow\quad
\left\langle\frac{\delta S}{\delta\phi(x)}\,\phi(y)\right\rangle=\delta(x-y)\,,
\end{gather}
and expressing the correlator of the interaction term in $\delta S/\delta\phi$ through $G$ and $\Gamma$. Each diagram in
Eqs.~\eqref{eq:SD3} and \eqref{eq:SD4} contains one vertex $h$ from $\delta S/\delta\phi$.
The tadpole has no other vertex. In the bubble and the sunset the second vertex is full. One
cannot simply replace $h$ by the full vertex: the diagram with two triangles sharing a line (the
``kite'') would then be counted twice. All other ingredients are full propagators and full
vertices.

\textit{The action parameters drop out.} The coupling $h$ is a constant, so the vertex equations
\eqref{eq:V3} and \eqref{eq:V4} tell us that $\Gamma(p_i)-\Sk[G,\Gamma](p_i)$ does not depend on the
momenta. Evaluating it at zero momenta, where $\Gamma=\lambda$, see Eq.~\eqref{eq:phys}, we find
\begin{equation}
h=\lambda-\Sk[G,\Gamma](0)\,.
\label{eq:h}
\end{equation}
Similarly, $\mu^2$ enters Eq.~\eqref{eq:Sigma} only through the polynomial $p^2+\mu^2$, which is
fixed by the definitions \eqref{eq:phys}. Thus Eqs.~\eqref{eq:Sigma}--\eqref{eq:h} form a closed
system for $G$ and $\Gamma$ in which only the parameters $m$ and $\lambda$ appear. In the
historical language, $h$ is the bare coupling, and the expansion of Eq.~\eqref{eq:h} in powers of
$\lambda$ gives the counterterms of renormalisation theory. As we will see, in our approach the
right-hand side of Eq.~\eqref{eq:h} is never computed on its own. In other words, the bare coupling $h$ never needs to be evaluated separately.

\section{Finite equations for QFT}
\label{sec:finite}

It is worth stressing that the procedure described in this section does not rely on the
infinities as such. What it does is to remove from the equations the parameters of the action ($\mu^2$,
$h$ and the normalisation of the field), which are not known, in favour of $m$ and $\lambda$, which are
defined through the Green's functions. This makes sense even in a theory in which all integrals
converge, for instance in quantum mechanics (a $\phi^4$ theory in one dimension, the anharmonic
oscillator). In four and six dimensions the same operation, in addition, removes all infinities.

Indeed, the system we have written is exact, but in four and six dimensions its loop integrals are
infinite. The reason is the behaviour at large loop momenta. Counting powers of momenta, a diagram with $E$ external legs
behaves as $\int\dd^dk\,k^{\omega-d}$ with $\omega=4-E$ in the $\phi^4$ theory and $\omega=6-2E$ in the $\phi^3$
theory, independently of the number of loops. Hence only two kinds of diagrams can be infinite:
the two-point ones ($\omega=2$) and the fundamental vertex ($\omega=0$). These are precisely the
subdiagrams which a primitive diagram does not contain. Therefore a primitive
diagram diverges only because of the region where all loop momenta are large together, and only
in a very simple way: in the vertex only the momentum-independent part diverges, while its dependence on
the external momenta is finite; in the mass operator only the terms $a+bp^2$ of the expansion in $p$ diverge
\cite{Weinberg:1959nj}. The diagrams of the mass operator equations contain the coupling $h$; their
infinities coming from smaller regions of loop momenta are compensated by the corresponding terms of
Eq.~\eqref{eq:h}, as explained below. The remarkable fact is that these are exactly the forms of the terms
which contain the action parameters: $h$ in the vertex equation and $p^2+\mu^2$ in the propagator.
Hence the infinities can be removed together with the action parameters, by differentiating the
equations. A derivative with respect to $m^2$ acting on a propagator produces one more propagator,
$\partial_{m^2}G=-G^2$ at tree level, and improves the convergence at large momenta by two powers,
while a derivative with respect to an external momentum improves it by one power. There are three
ways to use this.

\textit{Way 1.} Differentiate the equation for the mass operator twice with respect to $m^2$ and
the equation for the vertex once, keeping $\lambda$ fixed. In $\phi^4$ theory,
\begin{align}
\partial^2_{m^2}G^{-1}(p) &= -\partial^2_{m^2}\Sigma(p) + c_0 + c_1 p^2\,,\label{eq:way1a}\\
\partial_{m^2}\Gamma(p_i) &= \partial_{m^2}\Sk[G,\Gamma](p_i) - \partial_{m^2}\Sk[G,\Gamma](0)\,,
\label{eq:way1b}
\end{align}
where $c_0$ and $c_1$ (the second derivatives of the constants of the action) are fixed by the
definitions \eqref{eq:phys}, which give $c_0=\partial^2_{m^2}\Sigma(0)$ and $c_1=\partial^2_{m^2}\partial_{p^2}\Sigma(0)$.
Integrating twice over $m^2$ at fixed $p$ leaves two arbitrary functions of $p^2$; they are fixed by the
requirement that the loop corrections vanish when $m^2\to\infty$ at fixed $p$ (a very heavy particle
does not feel small momenta), which follows from dimensional analysis and Eq.~\eqref{eq:phys}
\cite{Ageeva:2026long}. The derivatives act on everything that
depends on $m^2$: on the full propagators, through $\partial G=-G\,(\partial G^{-1})\,G$, on the full
vertices, and on $h$ given by Eq.~\eqref{eq:h}.

\begin{figure}[t]
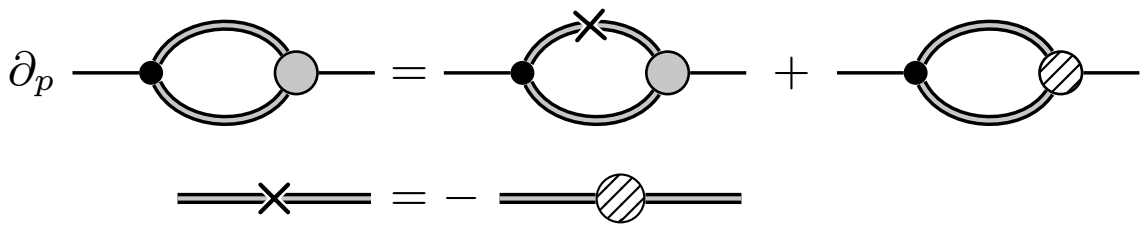

\centering
\begin{align*}
\partial_p\;\DbubbleAG &= \DbubbleAGderline\;+\;\DbubbleAGdervert\\[2pt]
\Gder &= -\;\DGderexpanded
\end{align*}
\caption{Way~2 in diagrams for the $\phi^3$ mass operator (one derivative is shown). A cross denotes
the derivative of the full propagator, $\partial G=-G\,(\partial G^{-1})\,G$, where $\partial G^{-1}$ (hatched blob on
the line) is given by the same equations; a hatched vertex is the derivative of the full vertex.}
\label{fig:way2}
\end{figure}

\textit{Way 2.} Differentiate the equation for the mass operator three times with respect to the
momentum and the equation for the vertex once,
\begin{align}
\frac{\partial^3 G^{-1}(p)}{\partial p_\mu\partial p_\nu\partial p_\rho} &= -\frac{\partial^3\Sigma(p)}{\partial p_\mu\partial p_\nu\partial p_\rho}\,,
\label{eq:way2a}\\
\frac{\partial\Gamma(p_i)}{\partial p_{1\mu}} &= \frac{\partial\Sk[G,\Gamma](p_i)}{\partial p_{1\mu}}\,.
\label{eq:way2b}
\end{align}
Here $\mu^2$ disappears completely, and $h$ remains only in the mass operator, where it is given by
Eq.~\eqref{eq:h}. The derivative acts on all lines and all vertices through which the external
momentum flows (Fig.~\ref{fig:way2}).

If the theory is massless, Way~1 is not available, and Way~2 may suffer from divergences at small
momenta if the derivatives are taken at zero momentum. Then there is a third possibility.

\textit{Way 3.} Instead of derivatives, take differences of the Green's functions at different
momenta. For the vertex one needs two momentum configurations,
\begin{equation}
\Gamma(p_i)-\Gamma(p_i') = \Sk[G,\Gamma](p_i)-\Sk[G,\Gamma](p_i')\,, \label{eq:way3a}
\end{equation}
and for the mass operator, which depends on $p^2$ only, three values of $p^2$, combined into the
second divided difference $\Sigma[p_0^2,p_1^2,p_2^2]$, which kills both a constant and a term
proportional to $p^2$.\footnote{For three distinct values $x_0,x_1,x_2$ of $x=p^2$,
\[
\Sigma[x_0,x_1,x_2]=\frac{1}{x_2-x_0}\left[\frac{\Sigma(x_2)-\Sigma(x_1)}{x_2-x_1}-\frac{\Sigma(x_1)-\Sigma(x_0)}{x_1-x_0}\right],
\]
which vanishes identically for $\Sigma=a+bx$.} The differences are taken under the integral sign; since the integrand
depends on the direction of $p$ (through $p\cdot k$) and not only on $p^2$, it is first averaged over
the directions of $p$ at fixed $p^2$. The differences of
full propagators are $G(k)-G(k')=-G(k)\,[G^{-1}(k)-G^{-1}(k')]\,G(k')$. This idea was proposed by
't~Hooft \cite{tHooft:2004bkn}; here it is applied to the closed system of
Section~\ref{sec:skeleton}.\footnote{In Ref.~\cite{tHooft:2004bkn} the differences are taken with the
help of a ``guiding path'' through each diagram and rewritten through full propagators and
vertices, but it is not specified how the 2-, 3- and 4-point functions themselves are written in
terms of full quantities without double counting. This is where the difficulty lies. In the
two-loop ``kite'' contribution to the mass operator of $\phi^3$ theory two infinite triangles share a
line: with two full vertices the diagram is counted twice, while with the coupling $g$ at one
end the infinity of the second triangle is left uncompensated, and a difference of external momenta,
which improves only the behaviour in the region where all loop momenta are large, does not remove
it. Therefore, in its original form, the procedure does not lead to finite expressions beyond one
loop. In the closed system of Section~\ref{sec:skeleton} the problem is solved by the coupling $h$
in the mass operator equation, expressed through Eq.~\eqref{eq:h}.}

In all three Ways the solution is obtained by integrating the finite equations back, which brings
two constants for the propagator and one for the vertex; they are fixed by the definitions of the
mass, of the normalisation of the field and of the coupling, Eq.~\eqref{eq:phys}.
The computation goes as follows. One inserts the tree-level values $G=1/(p^2+m^2)$, $\Gamma=\lambda$ and
$h=\lambda$ into the right-hand sides, computes the integrals (all of them converge), integrates back
and imposes Eq.~\eqref{eq:phys}; the resulting one-loop $G$ and $\Gamma$ are inserted into the
right-hand sides, and so on. \textit{Since what is inserted at each step is the already finite solution of
the previous step, the infinities of the subdiagrams never appear.} Starting from two loops one rule
must be respected: all terms which correspond to the same Feynman diagram (in particular, the terms
in which $h$ is expressed through Eq.~\eqref{eq:h} and the terms with the full vertex) are written
under one integral sign before integrating. For instance, in the kite the divergent sub-integration over one triangle is
compensated by the full vertex, and that over the other one by the corresponding term of
Eq.~\eqref{eq:h}; each of the two terms is infinite, while their combined integrand decreases fast
enough at large momenta. The cancellation takes place at the level of the integrand,
so that no value is ever assigned to a divergent integral.
Throughout the calculation we work directly in four dimensions
for $\phi^4$ theory and in six dimensions for $\phi^3$ theory,
without introducing a regulator at any intermediate stage.

Two statements should be distinguished here. The first concerns the solution. The Green's functions
of renormalised perturbation theory obey the same closed system, and hence the same finite equations
with the same definitions of $m$ and $\lambda$; since these equations determine the solution uniquely,
order by order, our solution coincides with the renormalised one and is therefore finite to all
orders. The second statement is stronger: every integral which has to be computed along the way is
convergent. This depends on how the terms are grouped, since individual terms are infinite. It
amounts to showing that, once all terms belonging to the same Feynman diagram are combined under one
integral sign, every divergent sub-integration is compensated by another term of the same diagram, so
that the combined integrand converges in every region where some of the loop momenta become large.
This is true at every order, for all three Ways. The vertex equations are identities for arbitrary parameters of the action. So, when these
parameters are replaced by their expressions of the type of Eq.~\eqref{eq:h}, the terms belonging to one Feynman diagram combine into
the integrand of the $R$-operation of Bogoliubov, which converges absolutely \cite{Bogoliubov:1957gp,Hepp:1966eg,Zimmermann:1969jj}. For Way~1 the derivatives with respect to the mass only improve the convergence of the
subdiagrams. The argument is given in \cite{Ageeva:2026long}. We have also checked this explicitly, for both theories, for all two-loop diagrams: for Ways~1 and 2 for every diagram, and for Way~3
for eight of the ten, the remaining two following from the same rules \cite{Ageeva:2026long}. Thus the infinite parameters of the conventional approach are not needed:
their role is played by the integration constants, which are the mass, the field normalisation
and the coupling defined through the Green's functions.

Note, however, that if the theory is nonrenormalisable (such as
$\phi^4$ or $\phi^3$ in dimensions higher than 4 and 6, respectively),
to get a finite system of equations one will have to use an infinite
number of operations described above. As a result, the observables
will depend on an infinite number of integration constants. This is
how nonrenormalisability manifests itself in a finite QFT formalism,
discussed here (see also \cite{Ageeva:2024qie}). We leave a detailed
treatment of nonrenormalisable theories within this framework for
future work.

\section{Conclusions}
\label{sec:concl}

To summarise, we have shown that a quantum field theory can be formulated as a closed system of
equations for the measurable quantities, the full propagator and the full vertex, in which only the
mass and the coupling, defined through the Green's functions, appear. Being equivalent to renormalised
perturbation theory, its solution is finite to all orders, and no infinite integral is met at any step of its
perturbative construction. All other Green's
functions follow from the skeleton expansion. The vertex is expressed through primitive diagrams,
whose infinities have exactly the same form as the terms containing the parameters of the action;
both disappear when the equations for the propagator and the vertex are differentiated twice and once
with respect to $m^2$ (three times and once with respect to the momenta, or when finite differences are
taken). The solution, constructed step by step with the mass and the coupling as integration
constants, reproduces the known results.

A natural question is what happens to anomalies, which in the conventional language are attributed to the
regularisation of infinities, when there is nothing to regularise. The answer, discussed in detail in
\cite{Ageeva:2026long}, is that anomalies are properties of the integration constants. The equations of a
massless theory are scale invariant, but the definitions of the mass and the coupling have to be made at
some momentum, and no solution with a nonzero coupling is scale invariant; the running of the coupling
follows, with its standard coefficients. Likewise, the integration constant of the triangle diagram can move
the violation of the Ward identities from one current to another, but cannot remove it, and the chiral anomaly
appears with its standard coefficient. In both cases the coefficients are given by convergent integrals.

Coming back to the ``point of divergence'' of the late 1940s: nothing prevented the founders of
quantum field theory from taking this road. Dyson's skeletons and the Schwinger--Dyson equations were
available in 1949--1951, and differentiation with respect to momenta was used by Ward and Salam at the
same time. Had this road been taken, the infinite bare parameters, the cutoffs and the counterterms
would never have entered the language of physics, and the question whether a light scalar requires a
fine-tuning against a cutoff could not even be formulated. Going from trees to loops would then
require only one more step: to write the equations for what is measured, rather than for what is put
into the Lagrangian.

We have restricted ourselves to the two simplest scalar theories here. In Ref.~\cite{Ageeva:2026phi34} we extend the formulation
to scalar theories with both cubic and quartic interactions.
In Ref.~\cite{Ageeva:2026gauge} we generalise it to arbitrary
renormalisable gauge theories with fermions and scalars,
allowing for spontaneous symmetry breaking, and apply it
to the Standard Model and supersymmetric QED. The extension to the use of the finite equations beyond perturbation
theory (they are exact, and nothing prevents one from solving them numerically) are left for future
work.

\begin{acknowledgments}
The authors are grateful to Konstantin Chetyrkin, Maxim Libanov, Dmitry Ageev and
Maxim Stepanov  for their useful comments and
careful reading of the manuscript.

The work of Y.A. on Section~3 has been supported by the Russian
Science Foundation Grant No.~24-72-10110.
The work of I.T. has been supported by a research grant (VIL57416) from VILLUM FONDEN.

The preparation of this paper was assisted by AI systems
(Claude by Anthropic and ChatGPT by OpenAI), which were also
used for symbolic and numerical verification. The authors
have checked all results and take full responsibility for them.
\end{acknowledgments}

\bibliographystyle{apsrev4-2}
\bibliography{fqft-refs}

\end{document}